\documentclass[conference]{IEEEtran}
\IEEEoverridecommandlockouts
\usepackage{graphicx}
\graphicspath{{figures/}}
\usepackage{cite}
\usepackage{amsmath,amssymb,amsfonts}
\usepackage{bm}
\usepackage{algorithmic}
\usepackage{graphicx}
\usepackage{textcomp}
\usepackage{xcolor}
\usepackage{tikz}
\usepackage{comment}
\usetikzlibrary{positioning, calc} 
\usepackage[ruled,vlined]{algorithm2e}
\def\BibTeX{{\rm B\kern-.05em{\sc i\kern-.025em b}\kern-.08em
    T\kern-.1667em\lower.7ex\hbox{E}\kern-.125emX}}
\begin{document}

\title{Online FIR System Identification from One-Bit Quantized Observations via Sliding--Window Variational Bayesian Expectation-Maximization
\thanks{This research was supported by the National Natural Science Foundation of China under Grants No. 62103083.}
}

\author{
\IEEEauthorblockN{
Siyuan Ye, Hongwei Wang, and Jiacheng He
}
\IEEEauthorblockA{
\textit{University of Electronic Science and Technology of China, Chengdu, China} \\
hongwei\_wang@uestc.edu.cn \\
}
}

\maketitle

\begin{abstract}
This paper studies online parameter estimation of FIR systems from one-bit quantized observations with a fixed threshold. To address the information loss and noise sensitivity caused by binary sensing, a sliding-window stochastic-approximation variational Bayesian EM algorithm is proposed. Based on a logistic approximation to the likelihood, the method introduces latent error variables with Gaussian-Gamma priors to reduce the effect of inconsistent observations, and applies the Jaakkola-Jordan bound to obtain closed-form local updates. Window-wise sufficient statistics are recursively combined, enabling online implementation without repeatedly processing all historical data. Simulations show that the proposed method achieves stable convergence, improved estimation accuracy, and faster recovery from large estimation perturbations compared with the recursive projection algorithm.
\end{abstract}

\begin{IEEEkeywords}
system identification, binary-valued observations, variational Bayesian inference, expectation-maximization, stochastic approximation, sliding-window
\end{IEEEkeywords}

\section{Introduction}

System identification aims to construct mathematical models of dynamic systems from measured input/output data. It provides an important basis for applications like prediction and control, and has been widely applied in industry~\cite{Ljung1999,liu2021robust}. Most classical identification methods rely on high-resolution measurements of continuous-valued outputs. However, high-resolution sensors and analog-to-digital converters generally increase hardware cost, energy consumption, communication bandwidth, and storage requirements, which limits their use in resource-constrained systems. One-bit system identification significantly reduces sensing, communication, and storage costs by using a simple comparator to record whether an output crosses a threshold. However, discarding amplitude information leaves only binary half-space constraints. This severe information loss increases sensitivity to measurement noise and erroneous observations. Consequently, achieving accurate and stable online parameter estimates under limited computational resources remains a critical challenge.

Several methods exist for quantized system identification. Wang et al. proposed an empirical-measure method, though it requires restrictive inputs or repeated observations \cite{Wang2003}. Bottegal et al. combined kernel-based priors with Bayesian inference to exploit structural information \cite{Bottegal2017}, while Godoy et al. developed batch maximum-likelihood and expectation-maximization methods \cite{Godoy2011}. Later, Wang et al. incorporated variational Bayesian inference into an EM framework \cite{Wang2021VB}. While these approaches effectively utilize statistical information, they are primarily designed for offline identification and require the storage and repeated processing of large datasets.

Recursive methods offer an online alternative with minimal storage and computational demands. Examples include Guo and Zhao's recursive projection algorithm—which relies on noise distribution functions \cite{GuoZhao2013}—and Song et al.'s stochastic approximation method for systems with ARMA noise \cite{Song2018}. Despite their efficiency, these sample-by-sample updates often suffer from fluctuating parameter trajectories because individual binary observations provide so little information. In contrast to the stable but resource-heavy batch methods, there remains a strong need for an approach that effectively balances computational complexity with stable estimation.

To achieve this balance, we propose a sliding-window variational Bayesian expectation-maximization algorithm for one-bit system identification. The method models binary probabilities using a smooth logistic function and introduces a latent error variable with a Gaussian--Gamma hierarchical prior to adaptively mitigate measurement disturbances and erroneous observations. By applying a quadratic variational bound to the nonconjugate logistic likelihood, the algorithm obtains closed-form local updates and a quadratic auxiliary function. Instead of processing the entire observation history, the algorithm updates variables within short, adjustable data windows of recent observations. This joint processing leverages neighboring observations to suppress individual sample noise while keeping storage and computational costs strictly controlled. Simulation results demonstrate that the proposed method achieves accurate, stable convergence. Compared to the recursive projection algorithm, it produces smaller trajectory fluctuations and faster recovery from large perturbations while maintaining manageable computational complexity.

\section{System Model and Problem Formulation}
\label{sec:problem}

Consider a finite impulse response (FIR) system modeled as
\begin{align}
    y_k = \phi_k^{\top}\theta + w_k
\end{align}
where $\phi_k \in \mathbb{R}^n$ is the known input signal vector at the $k$-th time index, $\theta \in \mathbb{R}^n$ is the unknown parameter vector to be estimated, and $w_k$ represents Gaussian measurement noise with zero mean and unknown variance, i.e., $w_k \sim \mathcal{N}(0, \sigma^2)$. The continuous output of the FIR system is measured by a binary sensor, yielding the one-bit quantized data
\begin{align} 
z_k &= \text{sign}(y_k - C) \notag \\ &= \begin{cases}  1,  & \text{if } y_k > C \\  -1, & \text{if } y_k \le C, \end{cases}
\label{signal_model}
\end{align}
where $C$ is a known threshold.

The objective of this work is to derive a sequential estimator to track the unknown parameter vector $\theta$. Each one-bit observation restricts the linear functional of $\theta$ to a half-space; for instance, $z_k = 1$ only certifies that $\phi_k^{\top}\theta + w_k > C$, providing no access to the continuous residual. Consequently, $\theta$ must be recovered solely from the variation of the observed sign patterns across different sequence of $\{\phi_k\}$. To enhance the accuracy and stability of the estimation, the parameter estimate is updated iteratively at each time step using a block of $M$ incoming one-bit observations.

Throughout the estimation process, we assume that both the input sequence $\{\phi_k\}$ and the threshold $C$ are exactly known. Furthermore, we assume that the input sequence satisfies the persistent excitation condition, meaning that there exist a positive integer $N \ge n$ and a constant $\epsilon > 0$ such that:
    \begin{equation}
        \sum_{l=k}^{k+N-1} \phi_l \phi_l^T \ge \epsilon I, \quad \forall k
    \end{equation}
where $I$ is an $n \times n$ identity matrix.

\section{Proposed Method}

In this section, we derived the proposed system identification method, in which the one-bit observations are processed sequentially using short sliding
windows. Let $L$ denote the window length, and the observation set in the $m$th window is $\bm Z_m\triangleq \{z_k| k\in \mathcal{W}_m\}$ where the sampling index $\mathcal{W}_m$ is defined as
\begin{align*}
\mathcal{W}_m
    =
    \left\{
        (m-1)L+1,\ldots,mL
    \right\}.
    \label{eq:pm_window}
\end{align*}
At each update, the local variational variables and sufficient statistics are recomputed within a variational Bayesian expectation-maximization framework. 

\subsection{Bayesian Representation}

The one-bit measurement in~\eqref{signal_model} is discontinuous due to the involvement of the $\text{sign}(\cdot)$ function. This will lead to difficulties of calculations. Therefore, we adopt a logistic function parameterized by a scaling factor $\kappa$ as a smooth approximation of the Heaviside function, i.e.,
\begin{equation}
    \sigma(\kappa x) = \frac{1}{1 + \exp(-\kappa x)}
\end{equation}
Accordingly, the likelihood of the output $\bm Z_{m}$ can be approximately written as follows
\begin{align}
p(\bm Z_m\mid\bm N_m,\bm\theta) & = \prod_{k\in\mathcal{W}_m} p(z_k\mid n_k,\bm\theta)\notag\\
& = \prod_{k\in\mathcal{W}_m}
    \sigma\left[
    \kappa z_k
    \left(
    \boldsymbol{\phi}_k^T\boldsymbol{\theta}
    +n_k-C
    \right)
    \right]. 
\end{align}
In this equation, the parameter $\kappa$ governs how sharply the probability of observing $z_k=+1$ transitions as the linear predictor crosses the threshold; larger $\kappa$ corresponds to a sharper, more confident response, smaller $\kappa$ to a shallower one.

To account for unknown disturbances and occasional abnormal binary observations, an auxiliary latent error variable $n_k$ is introduced for each sample. For a regular observation, the posterior distribution of $n_k$ is expected to concentrate around zero. For an observation that is inconsistent with the current system parameter, the heavy-tailed hierarchical prior allows $n_k$ to take a relatively large magnitude, thereby reducing the influence of that observation on the parameter update. To this end, $n_k$ is endowed with a
Gaussian--Gamma hierarchical prior, i.e.,
\begin{align}
    p(n_k|\beta_k) & = \mathcal{N} \left(0,\beta_k^{-1}\right)\\
    p(\beta_k)&= \mathrm{Gamma}(a_k,b_k)
\end{align}
where $a_k$ and $b_k$ are the hyperparameters of the Gamma distribution. This hierarchical structure imposes a heavy-tailed Student-t prior on each error variable $n_k$. Compared with a standard Gaussian prior, the heavy-tailed distribution offers greater tolerance for sign flip errors. Specifically, during the optimization process, it assigns larger precision weights to normal samples while substantially lowering the weights of flip error samples.

\subsection{VBEM inference}

In this considered identification problem, there are two different kinds of unknowns involved. Specifically, $\bm \theta$ is a deterministic and fixed system parameter, while $\{n_k,\beta_k\}$ are stochastic unknown parameters to model the possibly heavy-tailed noise. For this kind of problem, the EM framework is well suited, and we adopt it accordingly, i.e., $\bm \theta$ is treated as a parameter to be optimized, while $(n_k,\beta_k)$ are treated as latent variables to be marginalized via their posterior distribution. Specifically, the EM algorithm contains the following two steps:
\begin{align}
\text{E-Step:}& \notag\\
&Q\big(\bm \theta\mid\bm \theta^{(t)}\big) \notag\\
&\triangleq
  \mathbb{E}_{p(\bm N_m,\bm\beta_m|\bm Z_m,\bm\theta^{(t)})}\big [\log p(\bm Z_m, \bm N_m,\bm\beta_m\mid\bm \theta)\big] 
  \label{eq:Q_function}\\
  \text{M-Step:}&\notag\\
  & \bm \theta^{(t+1)}=\arg\max_{\bm\theta} Q(\bm \theta\mid\bm \theta^{(t)})
\end{align}
where $\bm N_m\triangleq \{n_k|k\in\mathcal{W}_m\}$, $\bm \beta_m\triangleq \{\beta_k|k\in\mathcal{W}_m\}$, $\bm \theta^{(t)}$ is the parameter estimation after $t$ iterations, $p(\bm Z_m,\{n_k,\beta_k\}_{k\in \mathcal{W}_m}\mid\bm \theta)$ is the complete-data likelihood. This EM iteration procedure is stopped when the following convergence condition holds
\begin{align}
\|\bm \theta^{(t+1)} - \bm \theta^{(t)}\| < \epsilon
\end{align}
where $\epsilon$ is a small tolerance. In the following, we show the details of the E-step and the M-step.

\subsubsection{E-Step} In the E-step, the exact posterior distribution is required. However, the true posterior distribution is intractable due to the complex integrals over the latent variables. To this end, we employ a variational Bayesian (VB) approach to obtain an approximate posterior distribution. Specifically, the following mean-field approximation is utilized~\cite{Fox2012}
\begin{align}
    q \left(
        \boldsymbol{N}_{m},
        \boldsymbol{\beta}_{m}
    \right)
    =
    \prod_{k\in\mathcal{W}_m}
    q(n_k)q(\beta_k).
    \label{eq:pm_mean_field}
\end{align}
The VB update rule is given as~\cite{Fox2012}
\begin{align}
\ln q^*(x_i)
=
\mathbb{E}_{q(\boldsymbol H_m\setminus\{x_i\})}
\left[
\ln p
\left(
\boldsymbol Z_m,
\boldsymbol H_m
\mid
\boldsymbol\theta
\right)
\right]
+\mathrm{const}.
\label{eq:pm_mean_field_rule}
\end{align}
where $x_i$ is a latent variable, and $\boldsymbol{H}_m$ is a collection of the entire latent variable, i.e., $\boldsymbol{H}_m \triangleq \{\bm N_m,\bm \beta_m\}$.

The logistic likelihood is not conjugate to the Gaussian prior. To obtain a closed-form variational update, the Jaakkola--Jordan inequality is employed~\cite{JaakkolaJordan2000}.
For any $\xi>0$,
\begin{align}
    \sigma(x)
    \geq
    \sigma(\xi)
    \exp
    \left[
        \frac{x-\xi}{2}
        -
        \lambda(\xi)
        \left(
            x^2-\xi^2
        \right)
    \right],
    \label{eq:pm_jj_bound}
\end{align}
where
\begin{align}
    \lambda(\xi)
    =
    \frac{\sigma(\xi)-1/2}{2\xi}
    =
    \frac{\tanh(\xi/2)}{4\xi} 
    \label{eq:pm_lambda}
\end{align}
For the $k$th observation, define $r_k \triangleq \boldsymbol{\phi}_k^T\boldsymbol{\theta}-C$, and then we have
\begin{align}
    p(z_k\mid n_k,\boldsymbol{\theta})
    &\geq
    \sigma(\xi_k)
    \exp
    \Bigg\{
        \frac{
            \kappa z_k(r_k+n_k)-\xi_k
        }{2} \notag\\
        & -
        \lambda(\xi_k)
        \left[
            \kappa^2(r_k+n_k)^2
            -
            \xi_k^2
        \right]
    \Bigg\}
    \label{eq:pm_sample_bound}
\end{align}

Retaining the terms that depend on $n_k$ and taking the expectation with respect to $\beta_k$ yield
\begin{align}
        \ln q(n_k)
         = &
        -\frac{1}{2}
        \left[
            \mathbb{E}(\beta_k)
            +
            2\kappa^2\lambda(\xi_k)
        \right]n_k^2 \notag
        \\
        &\qquad+
        \left[
            \frac{\kappa z_k}{2}
            -
            2\kappa^2\lambda(\xi_k)r_k
        \right]n_k + \text{constant}
    \label{eq:pm_log_q_n}
\end{align}
Consequently, we can obtain that $q(n_k)\sim \mathcal{N}
    \left(
        n_k\mid\mu_{n,k},\Sigma_{n,k}
    \right)$ where its mean and covariance are given as
\begin{align}
    \Sigma_{n,k}
    &=
    \frac{1}{
        \mathbb{E}(\beta_k)
        +
        2\kappa^2\lambda(\xi_k)
    },
    \label{eq:pm_n_variance}\\
    \mu_{n,k}
    &=
    \Sigma_{n,k}
    \left[
        \frac{\kappa z_k}{2}
        -
        2\kappa^2\lambda(\xi_k)
        \left(
            \boldsymbol{\phi}_k^T\boldsymbol{\theta}-C
        \right)
    \right].
    \label{eq:pm_n_mean}
\end{align}

Now let us turn to $\beta_k$. Apparently, $\beta_k$ satisfies
\begin{align}
    \ln q(\beta_k)
    =
    \mathbb{E}_{q(n_k)}
    \left[
        \ln p(n_k\mid\beta_k)
    \right]
    +
    \ln p(\beta_k)
    +
    \mathrm{const}.
    \label{eq:pm_log_q_beta_start}
\end{align}
Apparently, $q(\beta_k)$ is a Gamma distribution given by
\begin{align}
    q(\beta_k)
    &\sim
    \operatorname{Gamma}
    \left(
        \beta_k
        \mid
        a_k^*,b_k^*
    \right),
    \label{eq:pm_q_beta}\\
    a_k^*
    &=
    a_0+\frac{1}{2},
    \\
    b_k^*
    &=
    b_0
    +
    \frac{1}{2}
    \left(
        \mu_{n,k}^2+\Sigma_{n,k}
    \right).
\end{align}
According to the property of the Gamma distribution, we have
\begin{align}
    \mathbb{E}(\beta_k)
    =
    \frac{a_k^*}{b_k^*}
    =
    \frac{2a_0+1}{
        2b_0+\mu_{n,k}^2+\Sigma_{n,k}
    }.
    \label{eq:pm_beta_expectation}
\end{align}

In addition, the tightest quadratic bound is obtained by setting
\begin{align}
    \xi_k^2
    =
    \mathbb{E}_{q(n_k)}
    \left[
        \kappa^2
        \left(
            \boldsymbol{\phi}_k^T\boldsymbol{\theta}-C+n_k
        \right)^2
    \right].
    \label{eq:pm_xi_square}
\end{align}
which is exactly given by
\begin{align}
    \xi_k
    =
    \kappa
    \sqrt{
        \left(
            \boldsymbol{\phi}_k^T\boldsymbol{\theta}-C+\mu_{n,k}
        \right)^2
        +
        \Sigma_{n,k}
    }.
    \label{eq:pm_xi_update}
\end{align}

\subsubsection{M-Step}

For the $m$th window, let
$\widehat{\bm\theta}_m^{(0)}=\widehat{\bm\theta}_{m-1}$.
At the $t$th outer iteration, after the local variational distributions have been updated, the system parameter is estimated by maximizing the variational auxiliary function with respect to $\bm\theta$. Define
\begin{align}
&{Q}_m^{(t)}
\bigl(\bm\theta\mid\widehat{\bm\theta}_m^{(t-1)}\bigr)
\notag\\
&\triangleq
\mathbb{E}_{q^{(t)}(\bm N_m)q^{(t)}(\bm\beta_m)}
\biggl[
\log p\bigl(
\bm Z_m,\bm N_m,\bm\beta_m\mid\bm\theta
\bigr)
\biggr].
\label{eq:pm_Q}
\end{align}

Using the Jaakkola--Jordan bound, a quadratic lower bound on
$Q_m^{(t)}(\bm\theta)$ is given by
\begin{align}
\widetilde Q_m^{(t)}(\bm\theta)
=&
\frac{1}{|\mathcal{W}_m|}
\sum_{k\in\mathcal{W}_m}
\Bigg\{-\kappa^2\lambda\bigl(\xi_k^{(t)}\bigr)
\Delta
\notag\\
&\qquad\quad
+\frac{\kappa z_k}{2}
\left(
\bm\phi_k^T\bm\theta
-C+\mu_{n,k}^{(t)}
\right)
\Bigg\} + \Pi
\label{eq:pm_Q_lower}
\end{align}
where $\Pi$ is a constant that does not depend on $\bm\theta$, and $\Delta$ is given as
\begin{align}
\Delta&=
\left(
\bm\phi_k^T\bm\theta-C
\right)^2 +
\bigl(\mu_{n,k}^{(t)}\bigr)^2
\notag\\
&\qquad +
2\mu_{n,k}^{(t)}
\left(
\bm\phi_k^T\bm\theta-C
\right)+\Sigma_{n,k}^{(t)}
\label{eq:pm_second_moment_expansion}
\end{align}
Therefore, we have
\begin{align}
{Q}_m^{(t)}(\bm\theta)
=
-\frac{1}{2}
\bm\theta^T\bm A_m^{(t)}\bm\theta
+
\bigl(\bm b_m^{(t)}\bigr)^T\bm\theta
+\Pi',
\label{eq:pm_Q_quadratic}
\end{align}
where $\Pi'$ is similarly a constant that is free of $\bm\theta$, and $\bm A_m^{(t)}$ and $\bm b_m^{(t)}$ are, respectively, given by
\begin{align}
\bm A_m^{(t)}
&=
\frac{1}{|\mathcal{W}_m|}
\sum_{k\in\mathcal{W}_m}
2\kappa^2\lambda\bigl(\xi_k^{(t)}\bigr)
\bm\phi_k\bm\phi_k^T
\label{eq:pm_A_window}\\
\bm b_m^{(t)}
&=
\frac{1}{|\mathcal{W}_m|}
\sum_{k\in\mathcal{W}_m}
\left[
\frac{\kappa z_k}{2}
+
2\kappa^2\lambda\bigl(\xi_k^{(t)}\bigr)
\left(
C-\mu_{n,k}^{(t)}
\right)
\right]
\bm\phi_k
\label{eq:pm_b_window}
\end{align}

At the $t$th iteration, $\bm A_m^{(t)}$ and
$\bm b_m^{(t)}$ are incorporated into the stochastic-approximation
statistics as
\begin{align}
\overline{\bm A}_m^{(t)}
&=
(1-\gamma_m)\overline{\bm A}_{m-1}
+
\gamma_m\bm A_m^{(t)},
\label{eq:pm_A_sa}\\
\overline{\bm b}_m^{(t)}
&=
(1-\gamma_m)\overline{\bm b}_{m-1}
+
\gamma_m\bm b_m^{(t)},
\label{eq:pm_b_sa}
\end{align}
where
\begin{align}
\gamma_m=m^{-\alpha},
\qquad
\frac{1}{2}<\alpha\leq1.
\label{eq:pm_sa_step}
\end{align}
This choice satisfies
\begin{align}
\sum_{m=1}^{\infty}\gamma_m=\infty,
\qquad
\sum_{m=1}^{\infty}\gamma_m^2<\infty.
\label{eq:pm_sa_conditions}
\end{align}
The statistics are initialized as
$\overline{\bm A}_0=\delta\bm I$ and
$\overline{\bm b}_0=\bm 0$, where $\delta>0$ is a small constant.

The unconstrained candidate estimate at the $t$th outer iteration is
obtained by solving
\begin{align}
\left(
\overline{\bm A}_m^{(t)}+\varepsilon\bm I
\right)
\check{\bm\theta}_m^{(t)}
=
\overline{\bm b}_m^{(t)},
\label{eq:pm_linear_system}
\end{align}
where $\varepsilon>0$ improves numerical stability. A damped parameter
update is then employed:
\begin{align}
\widehat{\bm\theta}_m^{(t)}
=
(1-\eta)\widehat{\bm\theta}_m^{(t-1)}
+
\eta\check{\bm\theta}_m^{(t)},
\qquad
0<\eta\leq1.
\label{eq:pm_damped_update}
\end{align}

The updated estimate $\widehat{\bm\theta}_m^{(t)}$ is then used in the E-step of the next outer iteration. The proposed method is summarized in Algorithm~\ref{alg:sa_vbem}, in which only the $m$th sliding window is shown for the sake of clarity.

\begin{algorithm}[!t]
\LinesNumbered
\DontPrintSemicolon
\SetAlgoLined
\small

\KwIn{$\{z_k,\bm\phi_k\}_{k\in\mathcal W_m}$, $\widehat{\bm\theta}_{m-1}$, $\overline{\bm A}_{m-1}$ and
$\overline{\bm b}_{m-1}$, $C$, $\kappa$,
 $a_0,b_0$,
EM iteration number $R$,
VB iteration number $J$, $\alpha$, $\eta$, $\varepsilon$
}

\KwOut{
Updated estimate $\widehat{\bm\theta}_m$,
$\overline{\bm A}_m$, and $\overline{\bm b}_m$
}

Set
$\widehat{\bm\theta}_m^{(0)}
=
\widehat{\bm\theta}_{m-1}$;

Set $\gamma_m=m^{-\alpha}$;

Initialize
$\mu_{n,k}^{(0)}=0$,
$\Sigma_{n,k}^{(0)}=b_0/a_0$, and
$\mathbb E^{(0)}(\beta_k)=a_0/b_0$
for every $k\in\mathcal W_m$;

\For{$t=1,2,\ldots,R$}{

    Set
    $\mu_{n,k}^{(t,0)}=\mu_{n,k}^{(t-1)}$,
    $\Sigma_{n,k}^{(t,0)}=\Sigma_{n,k}^{(t-1)}$, and
    $\mathbb E^{(t,0)}(\beta_k)
    =
    \mathbb E^{(t-1)}(\beta_k)$;

    \For{$j=1,2,\ldots,J$}{

        \ForEach{$k\in\mathcal W_m$}{

            Update $\xi_k^{(t,j)}$ and
            $\lambda(\xi_k^{(t,j)})$ using
            \eqref{eq:pm_xi_update} and
            \eqref{eq:pm_lambda}, with
            $\widehat{\bm\theta}_m^{(t-1)}$;

            Update $\Sigma_{n,k}^{(t,j)}$ and
            $\mu_{n,k}^{(t,j)}$ using
            \eqref{eq:pm_n_variance} and
            \eqref{eq:pm_n_mean};

            Update $\mathbb E^{(t,j)}(\beta_k)$ using
            \eqref{eq:pm_beta_expectation};
        }
    }

    Set
    $\mu_{n,k}^{(t)}=\mu_{n,k}^{(t,J)}$,
    $\Sigma_{n,k}^{(t)}=\Sigma_{n,k}^{(t,J)}$, and
    $\mathbb E^{(t)}(\beta_k)
    =
    \mathbb E^{(t,J)}(\beta_k)$ ;

    Recompute $\xi_k^{(t)}$ for every
    $k\in\mathcal W_m$ using
    \eqref{eq:pm_xi_update} ;

    Compute $\bm A_m^{(t)}$ and $\bm b_m^{(t)}$ using
    \eqref{eq:pm_A_window} and
    \eqref{eq:pm_b_window} ;

    Compute $\overline{\bm A}_m^{(t)}$ and $\overline{\bm b}_m^{(t)}$ via \eqref{eq:pm_A_sa} and \eqref{eq:pm_b_sa};
    Update $\widehat{\bm\theta}_m^{(t)}$ via~\eqref{eq:pm_damped_update};  
}

Set
$\widehat{\bm\theta}_m
=
\widehat{\bm\theta}_m^{(R)}$,
$\overline{\bm A}_m
=
\overline{\bm A}_m^{(R)}$, and
$\overline{\bm b}_m
=
\overline{\bm b}_m^{(R)}$\;

\textbf{return}
$\widehat{\bm\theta}_m$,
$\overline{\bm A}_m$, and
$\overline{\bm b}_m$\;

\caption{The proposed method ($m$th window)}
\label{alg:sa_vbem}
\end{algorithm}

\section{Numerical Simulation}

In this section, four examples are presented to evaluate the proposed sliding-window SA--VBEM algorithm. We compare the proposed method with the well-known recursive projection algorithm (RPA) in \cite{GuoZhao2013}. In the simulations, we consider the following second-order FIR system
\begin{align}
    y_k
    =
    \boldsymbol{\phi}_k^T\boldsymbol{\theta}
    +
    w_k,
    \quad
    z_k
    =
    \operatorname{sign}(y_k-C),
\end{align}
where the true parameter is $\boldsymbol{\theta}=[1,2]^T$, and $\{w_k\}\sim\mathcal{N}(0,\sigma^2)$ is a zero-mean Gaussian sequence. Define the period-five excitation vector as
\begin{equation}
    \boldsymbol{u}_k
    =
    \begin{bmatrix}
        \cos\left(\frac{2\pi(k-1)}{5}\right)\\
        \sin\left(\frac{2\pi(k-1)}{5}\right)
    \end{bmatrix}.
\end{equation}
For the convergence experiment, $C=3$ and
$\boldsymbol{\phi}_k=[1,1]^T+\boldsymbol{u}_k$, which satisfies the persistent excitation condition with $N=5$ and has mean $\mathbb{E}[\boldsymbol{\phi}_k]=[1,1]^T$.

The signal-to-noise ratio is defined as
\begin{align}
    \mathrm{SNR}
    =    10\log_{10}\{
    \mathbb{E}
    [
    (
    \boldsymbol{\phi}_k^T\boldsymbol{\theta}
    )^2
    ]
   /    \sigma_w^2 \}
\end{align}
The sliding-window length is set to $L=10$. The initial estimate is $\widehat{\boldsymbol{\theta}}_0=[0,0]^T$. The damping coefficient is $\eta=0.7$, the Gamma hyperparameters are $a_0=b_0=0.5$, and the stochastic-approximation step size is $\gamma_m=m^{-0.9}$. Three global VB--EM iterations and at most ten local variational iterations are performed in each window. The logistic scale is fixed at $\kappa=1.5$. The entire number of samples is $T=1000$. The parameter estimation accuracy is evaluated by the normalized mean-square error
\begin{align}
    \mathrm{NMSE}
    =
    \|
    \widehat{\boldsymbol{\theta}}
    -
    \boldsymbol{\theta}
    \|_2^2
    /
    \|
    \boldsymbol{\theta}
    \|_2^2
\end{align}

\begin{figure}[t]
    \centering
    \includegraphics[width=0.7\linewidth]{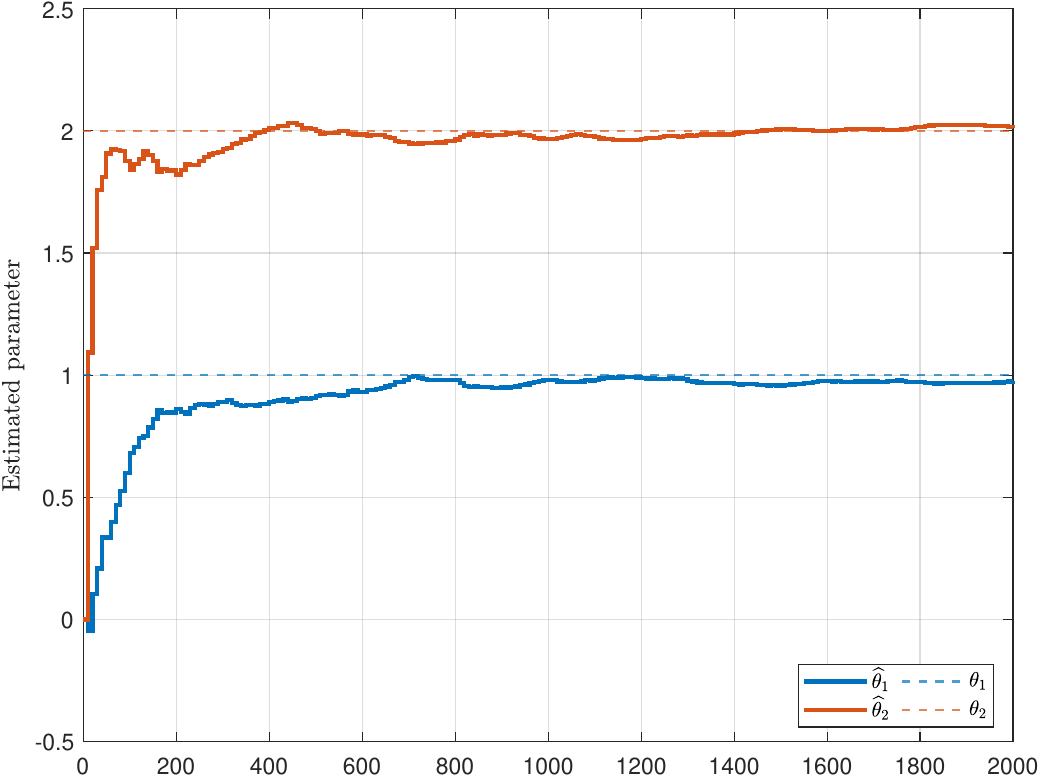}
    \caption{Parameter trajectories of the proposed algorithm at
    $\mathrm{SNR}=10$ dB.}
    \label{fig:e1}
\end{figure}

Fig.~\ref{fig:e1} shows the convergence of the proposed method when the SNR is $10$ dB. It can be seen that both parameter estimates converge steadily to their true values, demonstrating that the proposed algorithm can accurately identify the system using only short data windows.

We further compare the proposed method with RPA~\cite{GuoZhao2013} under a low-SNR condition. The noise follows $\mathcal{N}(0,3^2)$, corresponding to an SNR of $-5.56$ dB. For RPA, the gain obtained from its theoretical lower bound is $\beta=87$. For the proposed method, $\gamma_m=m^{-0.9}$ and $\kappa=0.5804$. In this comparison, $C=1$ and
$\boldsymbol{\phi}_k=\boldsymbol{u}_k$.

\begin{figure}[t]
    \centering
    \includegraphics[width=0.7\linewidth]{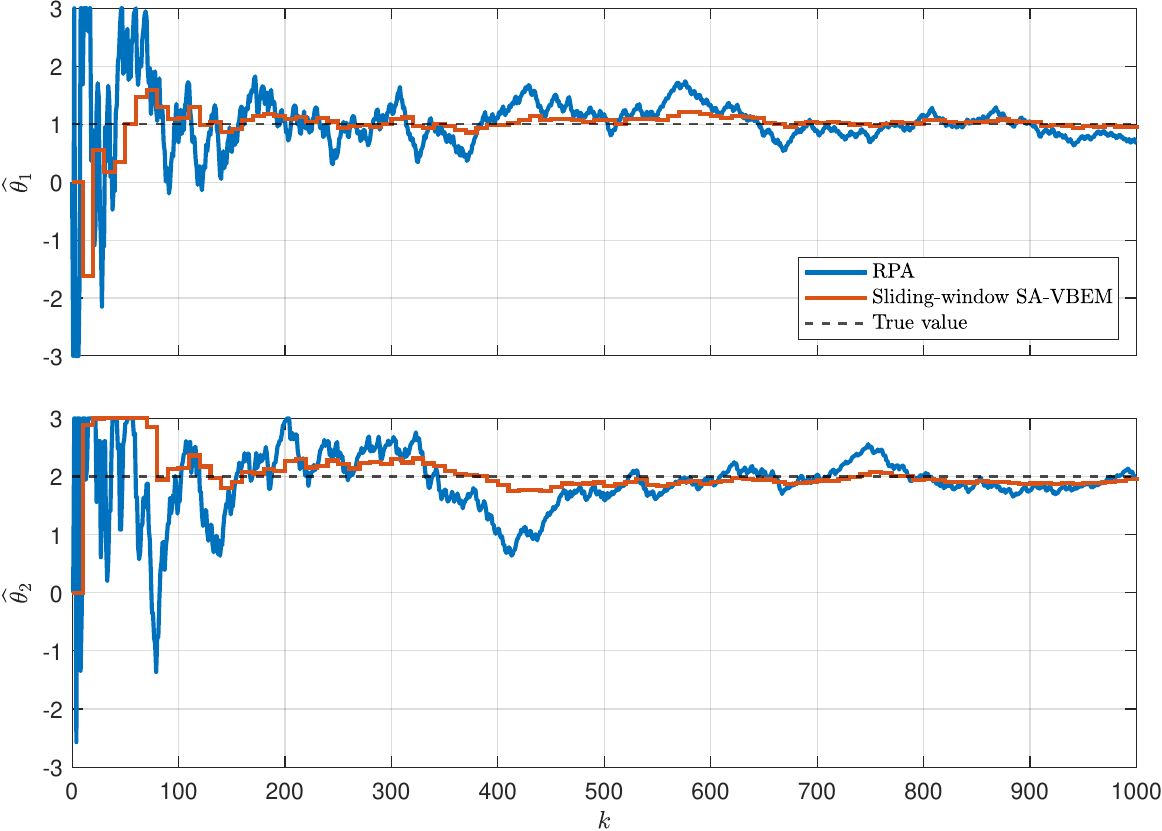}
    \caption{Parameter trajectories of the proposed algorithm and RPA when $\text{SNR}= -5.56$dB.}
    \label{fig:e2}
\end{figure}

Fig.~\ref{fig:e2} shows the parameter trajectories for one representative realization. Both algorithms approach the true parameter, while the proposed algorithm exhibits smaller deviations near the end of the observation period.

\begin{figure}[t]
    \centering
    \includegraphics[width=0.7\linewidth]{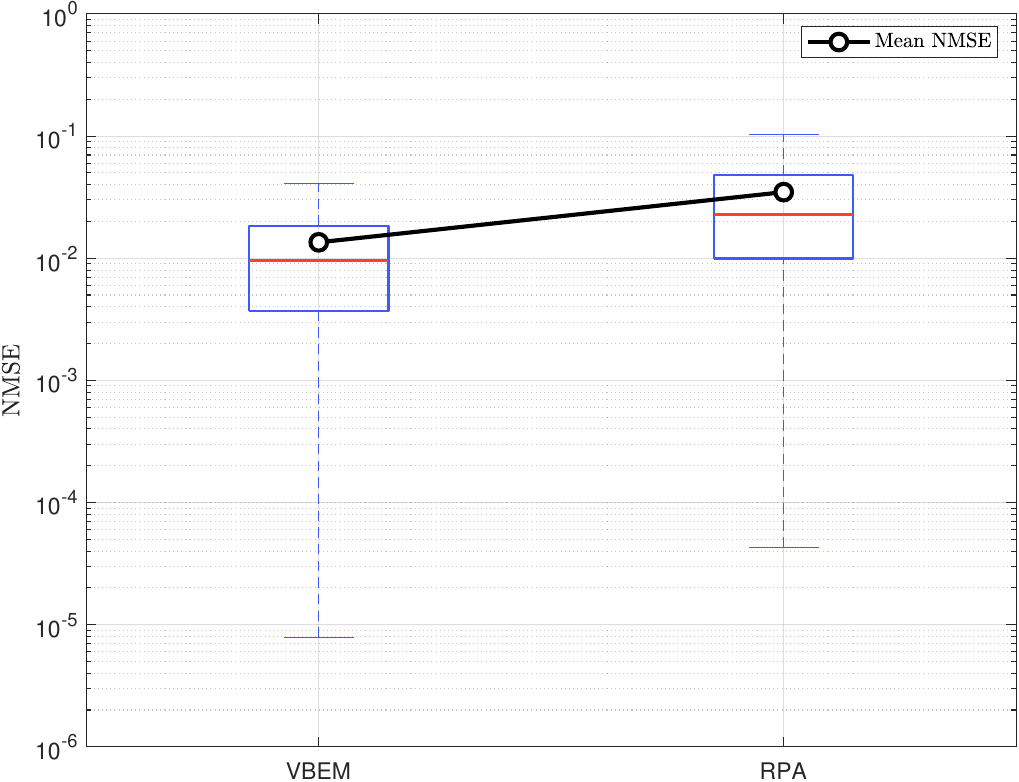}
    \caption{Final NMSE distributions of the proposed algorithm and RPA
    over $1000$ independent runs.}
    \label{fig:e3}
\end{figure}

Fig.~\ref{fig:e3} shows the NMSE of the proposed algorithm and the comparative RPA, evaluated over 1000 independent Monte Carlo runs. The proposed method achieves an NMSE of $1.35\times10^{-2}$, compared to $3.48\times10^{-2}$ for the RPA, demonstrating more reliable estimation under the considered conditions. While achieving this improved accuracy requires slightly more computational time, i.e., averaging $1.34\times10^{-3}$ s per 1000 samples compared to $2.24\times10^{-4}$ s for the RPA, the overall per-sample computational burden remains minimal.

\begin{figure}[t]
    \centering
    \includegraphics[width=0.7\linewidth]{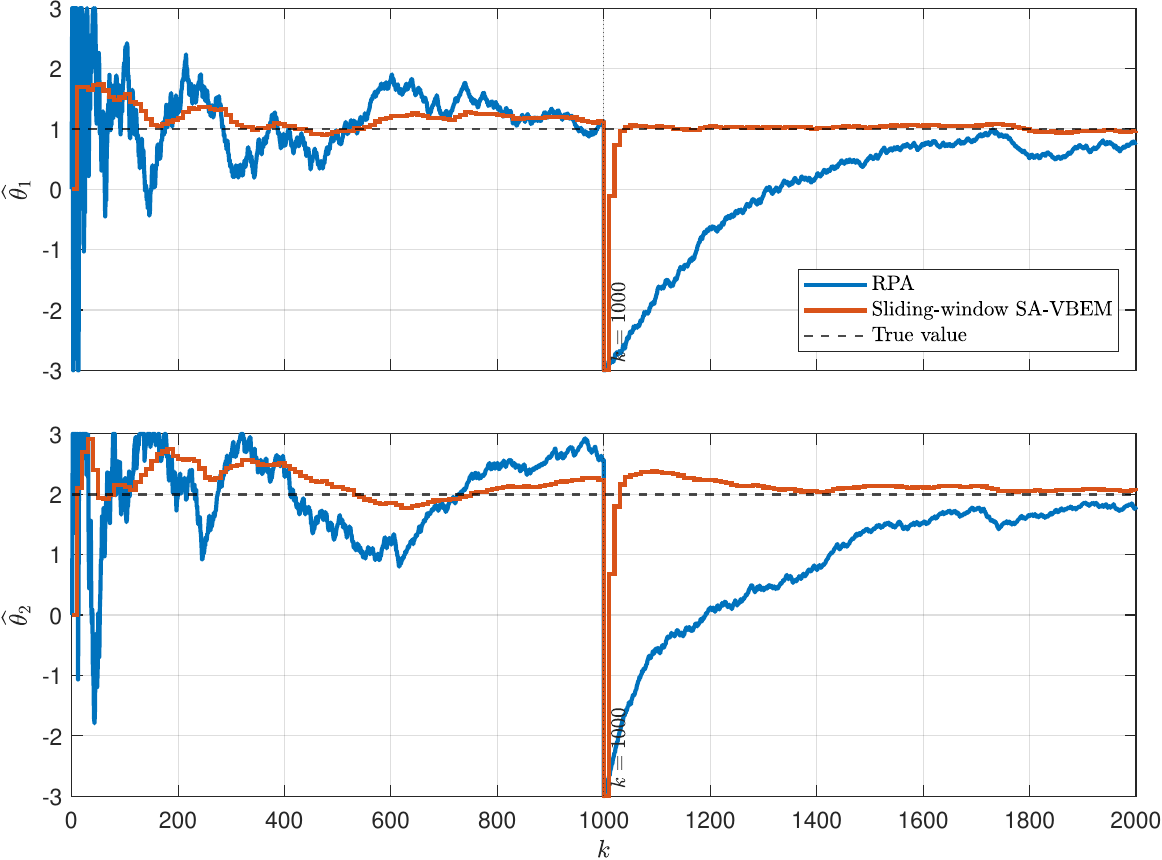}
    \caption{Recovery of the parameter estimates after both estimates are
    forced to $[-3,-3]^T$ at $k=1000$.}
    \label{fig:e4}
\end{figure}

Finally, the recovery capability of the two algorithms is examined with $T=2000$. At $k=1000$, the estimates of both algorithms are reset to $[-3,-3]^T$ whereas the true parameter remains unchanged. As shown in Fig.~\ref{fig:e4}, the proposed algorithm rapidly returns toward the true parameter, while RPA recovers considerably more slowly, demonstrating stronger recovery from large estimation perturbations.

\section{Conclusions}
This paper proposed a sliding-window SA-VBEM algorithm for online FIR system identification from one-bit quantized observations. By combining a logistic likelihood approximation, Gaussian-Gamma latent error modeling, and the Jaakkola-Jordan variational bound, the proposed method obtains closed-form local updates and recursively updates the global sufficient statistics through stochastic approximation. Compared with full-size VBEM methods, it avoids repeated processing of the full data record, while compared with purely recursive methods, it provides more stable window-wise statistical estimation. Simulation results show that the algorithm converges reliably, improves estimation accuracy under low-SNR conditions, and recovers faster from large estimation perturbations. Future work will consider adaptive tuning of the logistic scale, window length, and stochastic-approximation step size, as well as extensions to time-varying systems and unknown thresholds.

\bibliographystyle{IEEEtran}
\bibliography{reference_vbem}
\end{document}